%% file: main.tex
\documentclass[11pt]{article}

\usepackage{arxiv}
\usepackage{natbib}

\input{macros}

\usepackage{url}
\usepackage{xcolor}
\usepackage{tikz}
\usetikzlibrary{patterns}

\usetikzlibrary{arrows.meta}

\usepackage{microtype}
\usepackage{graphicx}
\usepackage{subcaption}
\usepackage{booktabs} 

\usepackage{algorithm}
\usepackage{algpseudocode} 

\usepackage{amsmath}
\usepackage{amssymb}
\usepackage{amsthm}
\usepackage{multirow}
\usepackage{array}
\usepackage{comment}
\usepackage{enumitem}

\usepackage{mathtools}

\newtheorem{theorem}{Theorem}[section]
\newtheorem{proposition}[theorem]{Proposition}

\newtheorem{definition}[theorem]{Definition}

\usepackage{hyperref}
\hypersetup{
  colorlinks=true,
  citecolor=blue,
  urlcolor=cyan,
  linkcolor=magenta,
}

\RequirePackage{siunitx}
\renewcommand{\headeright}{}

\newcommand\blfootnote[1]{%
  \begingroup
  \renewcommand\thefootnote{}\footnote{#1}%
  \addtocounter{footnote}{-1}%
  \endgroup
}

\usepackage[capitalize,noabbrev]{cleveref}

\title{Global Optimization for \\ Welfare Maximization in Games}

\renewcommand{\shorttitle}{Global Optimization for Welfare Maximization in Games}

\usepackage{footmisc}
\usepackage{authblk}

\author[1]{Rui Zheng}
\author[2]{Ryann Sim}
\author[1,3,4]{Antonios Varvitsiotis}
\affil[1]{Singapore University of Technology and Design, Singapore}
\affil[2]{National University of Singapore, Singapore}
\affil[3]{Centre for Quantum Technologies, National University of Singapore, Singapore}
\affil[4]{Archimedes/Athena Research Center, Greece}
\date{\vspace{-8ex}}

\begin{document}

\maketitle

\blfootnote{Contact: \nolinkurl{rui_zheng@mymail.sutd.edu.sg}, \texttt{ryannsim96@gmail.com}, \texttt{antonios@sutd.edu.sg}}

\begin{abstract}
Nash equilibrium and related equilibrium concepts are central to the study of multi-agent systems. However, equilibria need not be unique and can differ substantially in social welfare, making equilibrium selection important to guarantee system performance.
Computing a welfare-maximizing equilibrium is hard in general, and decentralized learning dynamics may converge to equilibria with arbitrarily low welfare.
We therefore study maximum-welfare equilibrium selection, focusing on Nash equilibria in finite normal-form games and local Nash equilibria in polynomial games. 
We show that both problems admit polynomial optimization formulations with basic closed semialgebraic (BCSA) constraints.
We then apply the moment/sum-of-squares (SOS) hierarchy to obtain a sequence of semidefinite programs (SDPs) whose optimal values provide upper bounds converging to the optimal welfare. 
We further introduce two subclasses of games for which the hierarchy converges at the first admissible relaxation order, so that a single SDP suffices to obtain the optimal welfare.
Empirically, our framework consistently returns maximum welfare equilibria compared to decentralized baselines, with improved scalability in our proposed subclasses.
\end{abstract}


\section{Introduction}
\input{sections/intro_rewrite}

\section{Moment-SOS Framework for Maximum-Welfare Equilibria}
\label{sec:convergence_theorem}
\input{sections/sos}

\section{First-Level Exactness for Structured Polynomial Games}
\label{sec:finite-exactness}
\input{sections/finite_convergence}

\section{Experimental Results}
\label{sec:experiments}
\input{sections/experiments}

\section{Discussion}
\input{sections/discussion}

\section*{Acknowledgements}
This work is supported by the MOE Tier 2 Grant (MOE-T2EP20223-0018), Ministry of Education Singapore (SRG ESD 2024 174), the CQT++ Core Research Funding Grant (SUTD) (RS-NRCQT-00002), the National Research Foundation Singapore and DSO National Laboratories under the AI Singapore Programme (Award Number: AISG2-RP-2020-016), and partially by Project MIS 5154714 of the National Recovery and Resilience Plan, Greece 2.0, funded by the European Union under the NextGenerationEU Program.

\section*{Generative AI Use}
In this work, we used generative AI tools to refine author-written drafts of proofs, improve the presentation of the manuscript, assist in writing code to implement our method, and sparingly assist in literature review.
We have reviewed all AI-assisted content: mathematical arguments were checked independently, generated code was tested, and any suggested references were verified. 
We take full responsibility for the final content of this work, including all text, claims, and artifacts produced with the assistance of generative AI.

\bibliographystyle{plain}
\bibliography{ref}

\newpage
\appendix
\section{Additional Preliminaries}
\label{appsec:add_prelims}
\input{appendix/add_prelims}

\section{Welfare Separation between NE and local NE}
\label{appsec:badKKT}
\input{sections/badkkt}

\section{Welfare Selection for CE and CCE in Finite Normal-Form Games}
\label{appsec:ce-cce}
\input{appendix/cecce}

\section{Proofs Omitted from Main Text}
\label{appsec:proofs}
\input{appendix/proofs}

\section{Additional Experimental Details}
\label{appsec:add_expts}
\input{appendix/add_expts}

\end{document}

%% file: macros.tex
\usepackage{amsmath,amsfonts}
\usepackage{stmaryrd}
\usepackage{booktabs}

\def\eqref#1{equation~\ref{#1}}

\def\1{\bm{1}}

\DeclareMathAlphabet{\mathsfit}{\encodingdefault}{\sfdefault}{m}{sl}
\SetMathAlphabet{\mathsfit}{bold}{\encodingdefault}{\sfdefault}{bx}{n}

\DeclareMathOperator{\rank}{rank}

\DeclareMathOperator{\PoA}{PoA}
\DeclareMathOperator{\PoL}{PoL}

%% file: sections/intro_rewrite.tex
Many modern decision-making systems involve multiple agents or players interacting in shared environments with heterogeneous objectives, and a central question is to understand the resulting equilibrium outcomes, which can be studied through the lens of multi-agent optimization and game theory.
Formally, we consider a model of games where each player $i$ chooses a strategy $x_i\in\mathcal X_i$ from a compact set $\mathcal{X}_i$ and receives utility $u_i(x_i,x_{-i})$, where $x_{-i}$ denotes the strategies of the other players. 
A profile $x^*\in\mathcal X=\prod_i\mathcal X_i$ is a \emph{Nash equilibrium (NE)} if for every player $i$,
\begin{equation}
u_i(x_i^*,x_{-i}^*)
\geq u_i(x_i,x_{-i}^*)
\qquad
\forall x_i\in\mathcal X_i,
\end{equation}
i.e., no player can improve their utility through a unilateral deviation. 
In finite normal-form games, where there are finite players and actions,~\cite{nash1951non} showed that an NE in mixed strategies always exists.
In continuous games, where $\mathcal{X}_i$ are nonempty, compact and convex and $u_i$ are continuously differentiable,~\cite{rosen1965existence} showed the existence of NE under the assumption that players' utility functions are concave, fixing $x_{-i}$. Nevertheless, without the assumption of concave utility functions, NE might not exist.
A standard relaxation is to require only \emph{first-order} stationarity of each player's best-response problem, i.e., 
holding the opponents' strategies fixed, no feasible direction has a positive utility derivative. Strategies that satisfy this condition are known as \emph{local Nash equilibria}~\citep{daskalakis2021complexity,daskalakis2023stay,ahunbay2026first,cai2024tractable}.
In a continuous game, letting $\nabla_{x_i}u_i(x)$ denote the gradient of a player $i$'s utility with respect to $x_i$,
a profile $x^*\in\mathcal X$ is a \emph{local Nash equilibrium (local NE)} if for every player $i$,
\begin{equation}
\left\langle
\nabla_{x_i}u_i(x^*),x_i-x_i^*
\right\rangle
\leq0
\qquad
\forall x_i\in\mathcal X_i.
\end{equation}
Crucially, local NE always exist, even without concavity.
Every NE satisfies these first-order conditions, and the two notions coincide in Rosen's class of concave games.
Local NE have been studied under alternative names in the literature, including \emph{variational Nash equilibria}~\citep{facchinei2003finite,rockafellar2018variational} and \emph{first-order Nash equilibria}~\citep{nouiehed2019solving,ostrovskii2021efficient}. 
To standardize terminology, going forward we use the nomenclature of \emph{local Nash equilibria}.


However, existence alone says little about the \emph{quality} of an equilibrium. A game may have several equilibria with substantially different outcomes for the players. From a systems perspective, this raises the question of equilibrium selection~\citep{harsanyi1988general}. 
A common measure of equilibrium quality is the \emph{social welfare}, $W(x):=\sum_i u_i(x)$, but it is well-known that there are games for which NE result in suboptimal social welfare, such as in the Prisoner's Dilemma. Moreover, in continuous games,
NE are a subset of local NE, so the latter can have worse welfare.
The potential inefficiency of Nash equilibria has been extensively studied through the price of anarchy (PoA), which compares the worst equilibrium outcome with the best achievable welfare~\citep{koutsoupias1999worst,roughgarden2015intrinsic}. Moreover, the worst-case efficiency of local NE was studied by~\cite{kulkarni2019efficiency}.
While these notions give a strong understanding of the worst-case quality of equilibria, they offer little insight into the \emph{computation} of high-welfare equilibria. Indeed,~\cite{gilboa1989nash,conitzer2008new} showed that finding an NE with maximal social welfare is NP-hard, even in two-player games. 


Motivated by the above, we investigate computational methods that can perform maximum-welfare equilibrium selection.
We focus on \emph{polynomial games}, where utilities are polynomial and strategy sets are basic closed semialgebraic (BCSA), meaning that they are defined by finitely many polynomial equalities and non-strict inequalities. 
This is a broad class which in particular contains normal-form games, extensive-form games with imperfect recall~\citep{piccione1997interpretation,tewolde2024imperfect} and continuous games with polynomial utilities~\citep{dresher1950polynomial,parrilo2006polynomial}. Hence, this allows us to capture maximum-welfare NE selection in finite normal-form games and maximum-welfare local NE selection in continuous games with polynomial utilities.
In both cases, we maximize social welfare $W(x)$ subject to the corresponding equilibrium conditions.
The welfare maximization problem then becomes a polynomial optimization problem,
which naturally lends itself to the use of Moment/Sum-of-Squares (SOS) hierarchies~\citep{parrilo2000structured,lasserre2001global} for computing globally optimal solutions.

\paragraph{Our Contributions and Techniques.}

In Section~\ref{sec:convergence_theorem}, we formulate both equilibrium-selection problems as polynomial optimization problems.
For finite normal-form games, NE conditions reduce to finitely many polynomial inequalities associated with pure-action deviations. For (continuous) polynomial games, we represent local NE through the KKT conditions of the players' best-response problems. We then apply the Moment-SOS hierarchy to maximize welfare over these equilibrium sets. Each relaxation level of the hierarchy is an SDP, and under mild conditions satisfied by our setting, the resulting upper bounds converge to the optimal welfare. We also show that, under mild genericity assumptions, the hierarchy exhibits finite convergence (cf. Theorem~\ref{thm:sos_equilibrium_selection}).

In Section~\ref{sec:finite-exactness}, we study
tractable subclasses for which maximum-welfare equilibria can be obtained efficiently. In particular, we identify two subclasses of games for which the hierarchy is exact at its \emph{first admissible relaxation order}, so that a single SDP suffices to obtain the optimal welfare.
First, we study a class of games related to the socially concave games introduced by~\cite{even2009convergence}, which we call \emph{socially SOS-concave} games. These are games for which the social welfare and strategy sets are SOS-concave~\citep{helton2010semidefinite}, which is a sufficient condition for concavity based on a sum-of-squares decomposition of the corresponding Hessians.
Second, we study a special case of the well-studied aggregative games~\citep{selten1970preispolitik} called \emph{common-interest aggregative} games, where players share the same utility function that depends on an aggregate of their strategies. We show that convergence of the Moment-SOS hierarchy occurs at the first admissible level for these classes, improving the scalability of our method.

Finally, in Section~\ref{sec:experiments}, we evaluate both welfare selection and the computational benefits of first-level convergence.
First, we compare SOS with decentralized dynamics in finite normal-form and continuous games. The dynamics can reach equilibria with different welfare, whereas SOS always selects welfare-maximizing equilibria in the tested instances.
Second, we evaluate the tractable subclasses studied in Section~\ref{sec:finite-exactness}, showing significant reductions in runtime compared to games outside these classes. We also examine how the runtime of our method scales with the number of players and the polynomial degree.

\paragraph{Related Work.}
\emph{SOS for Polynomial Games.}
Polynomial games have been studied since the work of~\cite{dresher1950polynomial}.
\cite{parrilo2006polynomial,laraki2012semidefinite} used SDPs to find the value of two-player zero-sum polynomial games, and~\cite{stein2008separable} applied similar techniques to separable games. Subsequently,~\cite{ahmadi2021semidefinite} utilized SDPs to solve bimatrix games by framing them as quadratic optimization problems, and \cite{nie2023convex,nie2024nash} used SOS methods to compute NE in $n$-player polynomial games under genericity assumptions. Recently,~\cite{bach2025sum} studied SOS relaxations for Nash value computation in min-max games,~\cite{leon2025certifying} used SOS hierarchies to certify concavity/monotonicity in polynomial games, and~\cite{zheng2026solving} used SOS methods to solve imperfect recall extensive-form games. 

\emph{Local Nash Equilibria in Games.}
The study of local Nash equilibria in games has been increasingly popular, and we refer the interested reader to~\cite{facchinei2003finite} for a comprehensive overview.
\cite{rockafellar2018variational,vlatakis2019poincare} focus on the computational aspects of these local notions. \cite{nouiehed2019solving,ostrovskii2021efficient} develop algorithms for computing approximate local Nash equilibria in structured non-convex min-max problems. 
\cite{cai2024tractable,ahunbay2026first} characterize broad local variants of NE relaxations that always exist in non-concave games.
Finally, \cite{kulkarni2019efficiency} formulated the notion of worst-case efficiency for local NE, and studied a subclass of convex continuous games where all local NE are efficient.

\emph{Welfare Maximization in Games.} The canonical refinements of Nash equilibria in normal-form games are correlated equilibria~\citep{aumann1974subjectivity} and coarse-correlated equilibria~\citep{moulin1978strategically}. Welfare maximization of these solution concepts can be written as linear programs
(see Appendix~\ref{appsec:ce-cce} for details). Due to this, we focus on max-welfare NE computation in this work. However, computing welfare optimal correlated and coarse-correlated equilibria is NP-hard in the broader class of \emph{succinct games}~\citep{papadimitriou2008computing,barman2015finding}. Finally,~\cite{kong2013welfare} used SOS methods based on Kantorovich polynomials to approximate max-welfare correlated equilibria in continuous games.


\paragraph{Notation.}
For a nonnegative integer $k$, let $\llbracket k\rrbracket:=\{1,\ldots,k\}$, with $\llbracket0\rrbracket:=\varnothing$.
We consider $N$ players indexed by $i\in\llbracket N\rrbracket$. 
Player $i$ chooses a strategy  $x_i\in\mathcal X_i\subseteq\mathbb R^{m_i}$, where $\mathcal X_i$ is player $i$'s feasible strategy set and $m_i$ is the dimension of the strategy vector.
Let $m:=\sum_{i=1}^N m_i$,
$\mathcal X:=\prod_{i=1}^N\mathcal X_i$, and  $x=(x_1,\ldots,x_N)\in\mathcal X$.
The tuple of all strategies except player $i$'s is denoted by $x_{-i}$. Player $i$'s utility is denoted by $u_i(x)$, and $\nabla_{x_i}u_i(x)$ denotes its gradient with respect to $x_i$ whenever it is differentiable. When $\mathcal X_i$ is described by polynomial constraints, $m_{i,g}$ and $m_{i,h}$ denote the numbers of inequality and equality constraints, respectively. We use $\langle\cdot,\cdot\rangle$ and $\|\cdot\|$
for the Euclidean inner product and norm.  Throughout the paper, $\mathcal X_{\mathrm{NE}}$ and $\mathcal X_{\mathrm{local}}$ denote the set of Nash equilibria and local Nash equilibria, respectively.

%% file: sections/sos.tex
Given that relevant notions of equilibria in finite normal-form games and non-concave games can be inefficient, we utilize sum-of-squares (SOS) techniques to obtain equilibria with maximal welfare. 
Crucially, the SOS framework applies when the welfare objective is polynomial and the equilibrium constraints of interest admit a BCSA description.




In what follows, we concretely show how to utilize our welfare-maximization framework in both 
\emph{(i) finite normal-form games}, where Nash equilibrium feasibility reduces to finitely many \emph{pure-deviation} inequalities; and
\emph{(ii) polynomial games}, where we maximize welfare over local NE as finitely representable
first-order equilibria. 
In the latter case, we express each player's first-order optimality condition via Karush-Kuhn-Tucker (KKT) multipliers.
In both regimes, the resulting selection problem is a polynomial optimization problem over a
BCSA set, which we approximate via the Lasserre Moment-SOS hierarchy~\citep{lasserre2001global}.


\paragraph{Finite normal-form games.}
Consider an $N$-player finite normal-form game, where player $i$ has action set $A_i=\{1,\ldots,m_i\}$.
A mixed strategy $x_i$ is specified as a probability for each action and lies in the simplex
$\mathcal X_i =\{x_i\in\mathbb R_{\geq0}^{m_i}:\sum_{a_i\in A_i}x_{i,a_i}=1\}$.
The utility $u_i(x)$ represents player $i$'s expected payoff under the joint mixed strategy $x$.

For finite normal-form games, it suffices to check deviations to pure actions.
Indeed, the utility from any mixed deviation is a weighted average of the utilities from its constituent pure actions.
Thus, $x^*$ is a Nash equilibrium 
in finite normal-form games if, for every player $i$,
\begin{equation}
\label{eq:finite-ne-conditions}
u_i(x_i^*,x_{-i}^*)
\geq
u_i(a_i,x_{-i}^*)
\qquad
\forall\, a_i\in A_i,
\end{equation}
where $u_i(a_i,x_{-i})$ denotes the expected utility when player $i$ chooses action $a_i$ with probability one.
Equation~(\ref{eq:finite-ne-conditions}) therefore gives the equivalent set of NE in finite normal-form games
$\mathcal X_{\mathrm{NE}}
=
\left\{
x\in\mathcal X:
u_i(x)-u_i(a_i,x_{-i})\geq0
\quad \forall i,\, \forall a_i\in A_i
\right\}$.
Together with the linear simplex constraints, these polynomial inequalities show that $\mathcal X_{\mathrm{NE}}$ is a compact BCSA set.
Maximum-welfare Nash equilibrium selection is therefore
the polynomial optimization problem
\begin{equation}
\label{eq:welfare_max_ne}
W^*_{\mathrm{NE}}
:= \max_x \left\{ W(x) :\ x\in\mathcal X_{\mathrm{NE}} \right\}.
\end{equation}


\paragraph{Polynomial games.}


Beyond finite normal-form games, we also consider \emph{polynomial games}.
Specifically, in an $N$-player polynomial game,
the utility $u_i(x)$ is a multivariate polynomial in the joint strategy profile $x$, and 
each strategy set $\mathcal X_i$ is assumed to be
nonempty, compact, convex, and BCSA. Formally, the BCSA assumption ensures that
\begin{equation}
\label{eq:Xi_poly}
\mathcal X_i
=\Bigl\{x_i:\ g_{ij}(x_i)\ge 0,\ j\in\llbracket m_{i,g}\rrbracket,\ \
h_{ik}(x_i)=0,\ k\in\llbracket m_{i,h}\rrbracket\Bigr\},
\end{equation}
where $g_{ij},h_{ik}$ are polynomials in $x_i$. 
This assumption includes standard strategy sets in games such as boxes, simplices, polytopes, and ellipsoids.
To obtain a polynomial formulation of local Nash equilibrium conditions, we introduce KKT multipliers for the constraints in Equation~(\ref{eq:Xi_poly}).
This representation requires constraint qualifications.
In particular, a common sufficient condition is
\emph{linear independence constraint qualification (LICQ)}, where the gradients of equality constraints and the gradients of active inequality constraints are linearly independent (e.g.,~\cite{nocedal1999numerical}). Under these conditions (applied player-wise), any local NE profile can be equivalently expressed via the KKT conditions, specifying a BCSA set involving $x^*$ and the dual variables. 

A profile $x^*\in\mathcal{X}$ \emph{is a local NE in KKT form}
if, for every player $i$, there exist multipliers
$\lambda_{ij}\ge 0$ and $\mu_{ik}\in\mathbb{R}$ such that
\begin{equation}
\label{eq:kkt-nash}
\begin{aligned}
\nabla_{x_i}u_i(x^*)
+\sum_{j=1}^{m_{i,g}}\lambda_{ij}\nabla_{x_i} g_{ij}(x^*)
+\sum_{k=1}^{m_{i,h}}\mu_{ik}\nabla_{x_i} h_{ik}(x^*)
&= 0,\\
g_{ij}(x^*)\ge 0,\ h_{ik}(x^*)=0,\
\lambda_{ij}\ge 0,\
\lambda_{ij}g_{ij}(x^*)=0
\quad &\forall j,k.
\end{aligned}
\end{equation}
If LICQ holds at every local NE, then it admits Lagrange multipliers and can be written in the KKT form. Thus, we have
$\mathcal X_{\mathrm{local}}=\left\{x\in\mathcal X:\exists(\lambda,\mu)\text{ such that }(x,\lambda,\mu)\text{ satisfies Equation~(\ref{eq:kkt-nash})}\right\}$.
Maximum-welfare local NE can therefore be selected via
\begin{equation}
\label{eq:welfare_max_kkt}
W^*_{\mathrm{local}}
:=\max_x \left\{ W(x) :\ x\in\mathcal X_{\mathrm{local}} \right\}.
\end{equation}

Problems~(\ref{eq:welfare_max_ne}) and~(\ref{eq:welfare_max_kkt}) are polynomial optimization problems over BCSA sets.
Hence we can apply the Lasserre Moment-SOS hierarchy
to obtain a sequence of SDP relaxations.

\paragraph{Moment-SOS hierarchy.}
We give a brief overview of the Moment-SOS hierarchy~\citep{lasserre2001global,laurent2008sums}; a detailed account of the technical preliminaries is given in Appendix~\ref{subsec:moment-sos_hierarchy}.
In this overview, we abuse notation and use $x$ for the full vector of optimization variables, which include the multipliers $(\lambda,\mu)$ in the local NE formulation.
Consider the polynomial optimization problem
$f^*:=\max_{x\in\mathcal X}f(x)$,
$\mathcal X:=\{x:g_j(x)\geq0,h_k(x)=0\}$.
Equivalently, we seek the smallest upper bound on $f$ over $\mathcal X$:
$f^*= \inf\{t:t-f(x)\geq0,\ \forall x\in\mathcal X\}$.
Checking polynomial nonnegativity directly is generally computationally difficult~\citep{murty1987some}. To deal with this, the SOS approach instead searches for an algebraic certificate of this nonnegativity over \emph{sum-of-squares} polynomials, which are (as the name suggests) sums of squared polynomials and hence nonnegative everywhere. 
An SOS certificate on $\mathcal X$ expresses $t-f$ as an SOS polynomial plus SOS-weighted inequality constraints and polynomial multiples of the equality constraints. On $\mathcal X$, the inequality contributions are nonnegative and the equality contributions vanish, so it holds that $t-f\geq0$.
Let $Q(\mathcal X)$ denote the quadratic module consisting of polynomials admitting such a certificate, and let $Q_d(\mathcal X)$ denote its truncation in which every term has degree at most $2d$.
Requiring $t-f\in Q_d(\mathcal X)$ gives the order-$d$ SOS relaxation $f_d^{\mathrm{sos}}:=\inf\{t:t-f\in Q_d(\mathcal X)\}$.
Note that this condition is sufficient for nonnegativity, but may exclude valid upper bounds whose certificates require higher degree. Consequently, $f_d^{\mathrm{sos}}\geq f^*$.
The problem can be formulated as a convex semidefinite program (SDP) and solved using standard SDP solvers.
Increasing $d$ permits higher-degree SOS weights and polynomial identities, which can certify upper bounds closer to $f^*$.
Every certificate available at order $d$ remains available at order $d+1$, so
$f^*\leq f_{d+1}^{\mathrm{sos}}\leq f_d^{\mathrm{sos}}$.
Thus, higher orders can tighten the bounds, at the cost of more polynomial coefficients and larger positive semidefinite matrices.
Under a mild Archimedean condition that $M-\|x\|^2\in Q(\mathcal X)$ for some $M>0$, which implies compactness of the feasible set $\mathcal X$, these bounds converge to $f^*$.
The dual SDP, called the moment relaxation, also provides upper bounds converging to $f^*$.
Beyond approximating the optimal value, the moment relaxation can also recover maximizers. In particular, if an optimal moment solution satisfies an appropriate \emph{flatness} condition (defined in Equation~(\ref{eq:flatness_condition})), 
expressed as an equality between ranks of moment matrices, global optimality is certified and maximizers can be extracted; see~\cite{henrion2005detecting} for more details.

\paragraph{Lagrange multiplier expressions.}

The KKT system Equation~(\ref{eq:kkt-nash}) is polynomial in $(x,\lambda,\mu)$.
When polynomial expressions for the multipliers are available~\citep{nie2024nash}, we substitute them into the full KKT system to obtain an equivalent polynomial system in $x$ alone.
For example, for $\mathcal X_i=[0,1]^{m_i}$ described by $x_{ij}\geq0$ and $1-x_{ij}\geq0$, the corresponding multipliers admit the expressions
$\lambda_{ij}(x)
=-(1-x_{ij})\frac{\partial u_i(x)}{\partial x_{ij}},\ \lambda_{i,m_i+j}(x)
=x_{ij}\frac{\partial u_i(x)}{\partial x_{ij}},\ j\in\llbracket m_i\rrbracket$;
for $\mathcal X_i=[-1,1]^{m_i}$ described by
$1-x_{ij}^2\geq0$, they are
$\lambda_{ij}(x)
=\frac12 x_{ij}\frac{\partial u_i(x)}{\partial x_{ij}}, \ j\in\llbracket m_i\rrbracket$.
Going forward, we use the reduced formulation whenever available to decrease the number of variables in the Moment-SOS relaxations.
The construction and further explicit formulas are provided in Appendix~\ref{appsec:lagrange}.

While the Moment-SOS hierarchy 
is typically guaranteed to converge only asymptotically, in our setting it can exhibit \emph{finite convergence}.
We use the standard notion of \emph{genericity}: a property is generic if it holds for all inputs outside a Lebesgue-measure-zero subset of the corresponding coefficient space~\citep{harris2013algebraic}.
Under generic utilities and constraint polynomials, \cite[Theorem~A.1]{nie2024nash} show that the associated KKT equations admit only finitely many complex solutions, 
which allows finite-convergence results to apply.
The following theorem establishes convergence and equilibrium-recovery guarantees for maximum-welfare NE selection in finite normal-form games and maximum-welfare local NE selection in polynomial games; its proof is given in Appendix~\ref{appsubsec:sos_equilibrium_selection}.
\begin{theorem}[Convergence of SOS equilibrium selection]
\label{thm:sos_equilibrium_selection}
The following statements hold: 
\begin{enumerate}
    \item[(i)] {(NE).} The Moment-SOS hierarchy applied to (\ref{eq:welfare_max_ne}) converges asymptotically to $W^*_{\mathrm{NE}}$.
    If flatness conditions hold at some order, it yields a maximum-welfare NE. 
    \item[(ii)] {(Local NE).} 
    Assume the local NE formulation satisfies the Archimedean condition.
    Then the Moment-SOS hierarchy applied to (\ref{eq:welfare_max_kkt}) converges asymptotically to $W^*_{\mathrm{local}}$.
    If flatness conditions hold at some order, it yields a maximum-welfare local NE.
    Moreover, if the utilities and constraint polynomials are generic,
    the hierarchy exhibits finite convergence.
\end{enumerate}
\end{theorem}


The Archimedean condition is automatically satisfied by the simplex constraints in finite normal-form games. For local NE selection after multiplier elimination, compactness of the strategy sets allows us to enforce the condition by adding a redundant ball constraint $M-\|x\|^2\geq0$ for sufficiently large $M$. Thus, an additional Archimedean assumption is required only for the \emph{unreduced} formulation in $(x,\lambda,\mu)$.
In finite normal-form games, each player's utility is affine in their own mixed strategies, so local NE coincide with NE, and the KKT formulation in Equation~(\ref{eq:kkt-nash}) also characterizes Nash equilibria.
For generic utilities, the finite-convergence guarantee for local NE thus extends to NE selection.

%% file: sections/finite_convergence.tex
The Moment-SOS hierarchy developed in Section~\ref{sec:convergence_theorem}
converges asymptotically under the Archimedean condition and exhibits finite convergence under suitable genericity assumptions. However, SOS is known to scale poorly in practice. To deal with this, we study structured game subclasses for which the hierarchy is exact (i.e., it converges) at the first admissible relaxation order. In other words, these are conditions under which maximal-welfare equilibria can be obtained by solving a \emph{single SDP}.


\subsection{Exactness in Socially SOS-Concave Games}
\label{subsec:sos-concavity}
Our first approach is to restrict the structure of the welfare function in the game to improve convergence. This approach has an important precedent:
\cite{even2009convergence} introduced \emph{socially concave games}, requiring a positive weighted sum of utilities to be jointly concave and each player's utility to be convex in the opponents' actions. These conditions imply concavity in each player's own action, making socially concave games a subclass of concave games in the sense of~\cite{rosen1965existence}. Several interesting classes of games are socially-concave, including linear Cournot competition~\citep{mas1995microeconomic} and linear resource allocation games~\citep{johari2004efficiency}.

For polynomials, verifying convexity or concavity is computationally difficult in general~\citep{ahmadi2013np}.
A natural alternative is to impose \emph{SOS-convexity}, a sufficient condition for convexity that can be checked through one SDP~\citep{helton2010semidefinite}.
For a vector $y \in \mathbb{R}^m$ of auxiliary variables, a polynomial $f(x)$ is SOS-convex if there exist finitely many polynomials $q_1,\dots,q_m$ such that for all $x,y\in\mathbb{R}^m$, it holds that $y^\top\nabla^2f(x)y =\sum_{k=1}^{m}q_k(x,y)^2$, and $f$ is SOS-concave if $-f$ is SOS-convex.
A natural ``SOS'' counterpart of socially concave games is to impose SOS-concavity of welfare and the defining inequality polynomials, together with SOS-convexity of each player's utility in the opponents' strategies. 
Note, however, that the objectives in (\ref{eq:welfare_max_ne}) and (\ref{eq:welfare_max_kkt}) only depend on utilities through the welfare, 
while individual utility constraints are encoded in the BCSA feasible-set description. This allows us to relax this SOS counterpart by dropping the individual-utility condition, leading to a broader class of games where individual utilities may be non-concave.
We therefore introduce the following class of socially SOS-concave games.





\begin{definition}[Socially SOS-concave games]
Consider a polynomial game with social welfare $W=\sum_{i=1}^N u_i$ and a nonempty, compact, convex BCSA set $\mathcal X=\{x:g_j(x)\geq0,\ j=1,\ldots,m_g,\ h_k(x)=0,\ k=1,\ldots,m_h\}$. The game is called a \emph{socially SOS-concave game} over $\mathcal X$ if $W$ and every $g_j$ are SOS-concave, and every $h_k$ is affine.
\end{definition}

The following proposition establishes first-level exactness in socially SOS-concave games, so that a single SDP suffices to obtain the optimal welfare. The proof is given in Appendix~\ref{appsubsec:sos-concave-exactness}.

\begin{proposition}
\label{prop:sos-concave-exactness}
Consider a socially SOS-concave game over $\mathcal X$. 
Let $d_0$ denote the first admissible relaxation order, i.e., $d_0:=\max_{j}\{\lceil{(\deg W})/2\rceil,\lceil({\deg g_j})/{2}\rceil\}$.
If Slater's condition holds, then the Moment-SOS hierarchy for maximizing $W$ over $\mathcal X$ is exact at order $d_0$.
\end{proposition}

Proposition~\ref{prop:sos-concave-exactness} 
applies to any solution concept that admits a BCSA description.
In particular, in a socially SOS-concave game, taking
$\mathcal X=\mathcal X_{\mathrm{NE}}$ or
$\mathcal X=\mathcal X_{\mathrm{KKT}}$ guarantees first-level exactness (i.e., an exact solution using only one SDP) for
max-welfare NE or local NE selection respectively.




\subsection{Exactness in Common-Interest Aggregative Games}
\label{subsec:aggregative-exactness}
Beyond concavity restrictions to the social welfare, we additionally consider a class of games related to the well-studied \emph{aggregative games}, which were initially introduced by~\cite{selten1970preispolitik}. Informally, an aggregative game is one where each player's utility depends on their own strategy and an \emph{aggregate} of all players' strategies. These games arise naturally in Cournot oligopolies, Bertrand competitions, weighted congestion games, and anonymous games~\citep{jensen2010aggregative,babichenko2013best,acemoglu2013aggregate}. Moreover, prior work has shown that equilibria with approximately optimal welfare can be obtained via mechanism design~\citep{cummings2015privacy} or optimization techniques~\citep{barman2015finding}. 

We study a subclass of aggregative games which we call \emph{common-interest} aggregative (polynomial) games, where all players share the same utility function depending only on the aggregate. These games are also a special case of common-interest games, which are strategically equivalent to potential games~\citep{monderer1996potential}. 
\begin{definition}[Common-interest aggregative games]\label{def:commoninterestaggregative}
    A common-interest aggregative game is an $N$-player game in which each player selects
$x_i\in[-1,1]$ and receives utility $u_i(x)=p(S(x))$, where $S(x):=\sum_{j=1}^N a_jx_j$, $a_j>0$ and $p$ is a univariate polynomial.
\end{definition}
By Definition~\ref{def:commoninterestaggregative}, the social welfare of the game is $W(x)=Np(S(x))$.
Let $A:=\sum_{i=1}^N a_i$. Since the attainable values
of $S(x)$ form the interval $[-A,A]$, it holds that
$W^*=N\max_{s\in[-A,A]}p(s)$.
Moreover, every global welfare maximizer is a Nash
equilibrium, and hence a local Nash equilibrium that admits a KKT representation. Therefore, $\max_{x\in\mathcal X_{\mathrm{NE}}}W(x)=
\max_{x\in\mathcal X_{\mathrm{KKT}}}W(x)=
\max_{x\in\mathcal X}W(x)=W^*$, 
where $\mathcal X=[-1,1]^N$.
The following result then establishes first-level exactness
in common-interest aggregative games, and is proved in Appendix~\ref{appsubsec:aggregative-exactness}.


\begin{proposition}
\label{prop:aggregative-exactness}
Consider a common-interest aggregative game with a nonconstant
$p$ of degree $m$. 
Let $d_0:=\lceil m/2\rceil$ denote the first admissible relaxation order. 
Then, the Moment-SOS hierarchy for maximizing $W$ over $\mathcal X=[-1,1]^N$ is exact at order $d_0$.
\end{proposition}

Unlike the SOS-concavity result, Proposition~\ref{prop:aggregative-exactness} obtains first-level exactness from the aggregative structure and allows non-concave welfare.
Since welfare maximization over the strategy box, NE, and local NE has the same optimal value in these games, the proposition also guarantees first-level exactness for max-welfare NE or local NE selection, certifying optimal welfare with one SDP.




%% file: sections/experiments.tex
\begin{table*}[t]
\caption{Equilibrium selection in two-equilibrium congestion games: SOS vs.\ MWU and RM$^+$.
Each game has two pure Nash equilibria $(A,C)$ and $(B,D)$.
For MWU and RM$^+$ we run $100$ random interior initializations and report \emph{MaxW/$100$}, the number of runs (out of $100$) that converge to the max-welfare equilibrium.}
\centering
\small
\setlength{\tabcolsep}{3.8pt}
\renewcommand{\arraystretch}{1.05}
\begin{tabular}{c|cc|cc|cc}
\hline
\multirow{2}{*}{Game}
& \multirow{2}{*}{$W(A,C)$}
& \multirow{2}{*}{$W(B,D)$}
& \multicolumn{2}{c|}{MaxW/$100$}
& \multirow{2}{*}{SOS welfare}
& \multirow{2}{*}{SOS NE}
\\
\cline{4-5}
& & & MWU & RM$^+$ & & \\
\hline
1  & -13.59 & -23.40 & 73 & 91 & -13.5876 & (A,C) \\
2  &  -6.74 & -18.26 & 74 & 97 &  -6.7426 & (A,C) \\
3  &  -9.62 &  -5.28 & 62 & 85 &  -5.2835 & (B,D) \\
4  &  -6.98 &  -9.12 & 56 & 89 &  -6.9757 & (A,C) \\
5  & -11.94 & -21.05 & 63 & 94 & -11.9387 & (A,C) \\
6  &  -5.22 & -18.00 & 80 & 96 &  -5.2214 & (A,C) \\
7  &  -6.47 &  -5.64 & 40 & 98 &  -5.6444 & (B,D) \\
8  & -14.21 & -18.83 & 55 & 80 & -14.2088 & (A,C) \\
9  & -19.82 &  -3.81 & 99 & 99 &  -3.8117 & (B,D) \\
10 & -16.27 & -21.82 & 51 & 81 & -16.2705 & (A,C) \\
\hline
\end{tabular}
\label{tab:mwu_sos_random_cg}
\end{table*}

In light of our theoretical results, we (i) corroborate the global optimality of our SOS technique, and (ii) analyze the runtime improvements that can be obtained in the structured subclasses developed in Section~\ref{sec:finite-exactness}. We provide an overview of our results in this section, with full experimental details deferred to Section~\ref{appsec:add_expts} due to space constraints.

\paragraph{Global Optimality of SOS.}
We run the SOS program in both finite normal-form games and non-concave polynomial games. For the former, we focus on congestion games and compare our method with linear multiplicative weights update (MWU)~\citep{palaiopanos2017multiplicative} and regret matching$^+$ (RM$^+$)~\citep{anagnostides2025convergence}, which are online-learning dynamics. We randomly construct 50 games with multiple NE, and Table~\ref{tab:mwu_sos_random_cg} reports $10$ of these games for illustration.
Both MWU and RM$^+$ converge to different equilibria from different initializations, indicating that while online-learning dynamics
can reliably \emph{compute} an equilibrium, they might not reliably \emph{select} the welfare-optimal NE when multiple NE exist.
Across $50$ game instances and $100$ initializations per-instance, MWU reaches the max-welfare NE  in $67.88\%$ of runs,
while RM$^+$ reaches it in $88.90\%$ of runs, with nontrivial failure rates in some games.
In contrast, SOS converges to the max-welfare NE at relaxation order $2$ (truncation degree $4$) and recovers a maximum-welfare NE in all $50$ instances, with an average runtime below $20$\,ms per instance.
Full details are given in Appendix~\ref{subsec:exp_finite}.

We also compare our method to the STay-ON-the-Ridge (STON'R) method of~
\cite{daskalakis2023stay} in non-concave games. Since STON'R only applies to two-player zero-sum games, we modify the game utilities using polynomial functions to induce non-constant welfare while maintaining identical NE and local NE sets. Across $50$ game instances, SOS selects a welfare-maximizing
local NE in every instance at relaxation order $3$ (truncation degree $6$). Meanwhile, STON'R converges to the same local NE in each instance, and does not account for the nonconstant welfare.
Full details are given in Appendix~\ref{subsec:exp_kkt}.

\paragraph{Socially SOS-Concave Games.} We construct a family of polynomial games where individual utilities are fixed to be non-concave throughout, and a parameter $\theta$ changes the social welfare from SOS-concave to non-concave. These two settings are constructed to have the same equilibrium set and polynomial degree. Table~\ref{tab:sos-concavity-runtime} shows the runtimes for a 24-player game in this family. The socially SOS-concave version of the game is solved at a relaxation order of $1$, requiring under 0.02 seconds, whereas the non-concave version was solved at a relaxation order of 2, taking $\approx 564.5$ seconds.
Full details are given in Appendix~\ref{subsec:sos-concavity-experiment}.

\begin{table*}[t]
\centering
\small
\setlength{\tabcolsep}{4pt}
\caption{Moment-SOS results for socially SOS-concave games with $24$ players.
$d$ is relaxation order, $W^*$ is true maximum welfare, $U_d$ is order-$d$ SOS upper bound,
and $\varepsilon_d$ is its relative error against $W^*$.}
\label{tab:sos-concavity-runtime}
\begin{tabular}{lcrrrrr}
\toprule
Welfare & $d$ & $W^*$ & $U_d$
& $\varepsilon_d$ & Runtime\\
\midrule
SOS-concave
&1&80&80.00
&$3.77\times10^{-11}$
&0.0176\,s\\
Non-concave
&1&120&128.00
&$6.67\times10^{-2}$
&0.0179\,s\\
Non-concave
&2&120&120.00
&$4.76\times10^{-10}$
&564.471\,s\\
\bottomrule
\end{tabular}
\end{table*}

\begin{table}[t]
\centering
\small
\setlength{\tabcolsep}{5pt}
\caption{Moment-SOS runtime (seconds) for common-interest
aggregative games with $N$ players and utility degree $m$.
Each instance is solved at its first admissible order $d_0=m/2$.
All $16$ instances attain the shared-utility optimum $3$
and welfare optimum $3N$ within numerical tolerance,
with maximum relative error $3.72\times10^{-9}$.}
\label{tab:aggregative-first-level-runtime}
\begin{tabular}{rrrrr}
\toprule
$N$ & $m=2$ & $m=4$ & $m=6$ & $m=8$\\
\midrule
2 & 0.0080 & 0.0090 & 0.0111 &   0.0154\\
4 & 0.0083 & 0.0137 & 0.0348 &   0.1819\\
6 & 0.0085 & 0.0206 & 0.3048 &   9.7617\\
8 & 0.0090 & 0.0528 & 4.2871 & 214.4614\\
\bottomrule
\end{tabular}
\end{table}

\paragraph{Common-Interest Aggregative Games.} We construct a family of common-interest aggregative games where $N$ is the number of players and $m$ is the degree of the shared utility polynomial. Running our method for $N,m \in \{2,4,6,8\}$, all
$16$ configurations attain numerical exactness at their respective first
admissible orders, with maximum relative error
$3.72\times10^{-9}$.
Table~\ref{tab:aggregative-first-level-runtime}
shows the runtime of these experiments, showing that at relatively low degree ($m=2,4$), the SOS hierarchy converges quickly.
Conversely, for degree $8$ games, increasing the number of players to 8 significantly raises the runtime. This indicates that while the common-interest aggregative structure allows for guaranteed convergence of the first step of the SOS hierarchy, the runtime required to solve the single SDP could be expensive for larger games.
Full details are given in Appendix~\ref{subsec:aggregative-exactness-experiment}.

%% file: sections/discussion.tex
Our results suggest that global polynomial optimization techniques can be leveraged to obtain socially optimal equilibria in games.
However, the underlying computational hardness of the problem ensures that there is no free lunch: our method, while efficient for smaller games, could be computationally expensive in large-scale settings. Moreover, even in subclasses that guarantee convergence in a single SDP, the runtime of our method can grow significantly. In the latter case, these observations about the empirical efficacy of our method are tied directly to the choice of SDP solver, which is an active area of research~\citep{majumdar2020recent}. From a game-theoretic perspective, there are several interesting future directions. First, it is important to derive broader subclasses of games for which first-level exactness is guaranteed. Second, identifying subclasses of non-concave games where \emph{all} local NE are welfare-efficient would circumvent the need for equilibrium selection. 
We show in Appendix~\ref{appsec:badKKT} that even in games with optimal PoA, the efficiency of local NE can be arbitrarily bad, further motivating this line of work.
However, there is a subtle point to be noted here: a class of welfare-efficient nonconcave games is only useful insofar as local NE can be efficiently computed. Since local NE are PPAD-hard to compute even in two-player zero-sum non-concave games~\citep{daskalakis2021complexity,bernasconi2026complexity}, it is crucial to first study tractable subclasses for which local NE can be obtained efficiently.



%% file: appendix/add_prelims.tex
\subsection{Moment-SOS hierarchy}
\label{subsec:moment-sos_hierarchy}
We briefly review the Lasserre Moment-SOS hierarchy for polynomial optimization; see
\cite{lasserre2009moments,laurent2008sums} for comprehensive treatments.
Consider the polynomial optimization problem
\begin{equation}\label{eq:gen-pop}
f^* \;:=\; \max_{x\in\mathcal X} f(x),
\end{equation}
where $\mathcal X\subset\mathbb R^m$ is a BCSA set 
\[
\mathcal X
:=
\Bigl\{x\in\mathbb R^{m}:\ g_j(x)\ge 0,\ j\in\llbracket m_g\rrbracket,\;\;
h_k(x)=0,\ k\in\llbracket m_h\rrbracket\Bigr\},
\]
for polynomials $g_1,\dots,g_{m_g},h_1,\dots,h_{m_h}\in\mathbb R[x]$.
For a multi-index $\alpha\in\mathbb N^m$, let $x^\alpha:=\prod_{i=1}^m x_i^{\alpha_i}$ and
$|\alpha|:=\sum_{i=1}^m \alpha_i$; for $\alpha,\beta\in\mathbb N^m$, the sum is componentwise,
$(\alpha+\beta)_i=\alpha_i+\beta_i$.
Denote by $\mathbb R[x]$ the ring of real polynomials in $x\in \mathbb R^m$, and by
$\mathbb R[x]_d$ the vector space of polynomials of degree at most $d$
(with dimension $\binom{m+d}{m}$).

A sequence $y=(y_\alpha)_{\alpha\in\mathbb N^m}\subset\mathbb R$ defines the
Riesz functional $L_y:\mathbb R[x]\to\mathbb R$ via $L_y(x^\alpha)=y_\alpha$.
For an integer $d\ge 0$, the \emph{degree-$d$ moment matrix} $M_d(y)$ is the symmetric matrix indexed by
multi-indices $\alpha,\beta$ with $|\alpha|,|\beta|\le d$, whose entries are 
$M_d(y))_{\alpha,\beta}=y_{\alpha+\beta}$.
Given a polynomial $g(x)=\sum_{\gamma} g_\gamma x^\gamma$, the \emph{degree-$d$ localizing matrix}
of $y$ with respect to $g$ is defined by
\[
\bigl(M_d(g\star y)\bigr)_{\alpha,\beta} :=
L_y\bigl(g(x)\,x^{\alpha+\beta}\bigr)= \sum_{\gamma} g_\gamma\, y_{\alpha+\beta+\gamma},
\]
where $|\alpha|,|\beta|\le d-\lceil\frac{\deg(g)}{2}\rceil$.
Let $\Sigma[x] := \bigl\{\sigma\in\mathbb R[x]:\ \sigma(x)=\sum_i q_i(x)^2,\ q_i\in\mathbb R[x]\bigr\}$
be the cone of SOS polynomials, and let $\Sigma[x]_d$ denote those of degree at most $2d$.
The quadratic module associated with $\mathcal X$ is
\[Q(\mathcal X)\ :=\  \bigl\{\sigma_0 + \sum_{j=1}^{m_g}\sigma_j g_j + \sum_{k=1}^{m_h} p_k h_k:\;\sigma_0,\sigma_j\in\Sigma[x],\; p_k\in\mathbb R[x] \bigr\},
\]
Its truncation at degree $d$, denoted $Q_d(\mathcal X)$, consists of those elements satisfying
$\deg(\sigma_0)\le 2d$, $\deg(\sigma_j g_j)\le 2d$, and $\deg(p_k h_k)\le 2d$.
The quadratic module \(Q(\mathcal X)\) is \emph{Archimedean} if there exists \(M>0\) such that
\begin{equation}
\label{eq:archimedea}
    M - \|x\|^2
  \;\in\;
  Q(\mathcal X).
\end{equation}
The Archimedean condition is mild and is satisfied in many standard cases. For example, it holds when the defining inequalities are affine, or when at least one constraint induces boundedness via a compact set $\{x:\ g_j(x)\ge 0\}$ for some $j$ (see, e.g., \cite{lasserre2009convexity}).  
Moreover, whenever $\mathcal X$ is known to be bounded (so $\|x\|^2\le M$ on $\mathcal X$ for some $M$), one can simply add the redundant ball constraint $M-\|x\|^2 \ge 0$ to the description of $\mathcal X$, which guarantees that $Q(\mathcal X)$ is Archimedean.

Define
$d_f := \lceil\frac{\deg(f)}{2}\rceil$, $d_g :=\max_j \lceil\frac{\deg(g_j)}{2}\rceil$, $d_h :=\max_k \lceil\frac{\deg(h_k)}{2}\rceil$, and $d_\mathcal{X} := \max \{d_g, d_k\}$.
For $d\ge d_0:=\max\{d_f,d_{\mathcal X}\}$, the order-$d$ SOS relaxation of Equation~(\ref{eq:gen-pop}) is
\begin{equation}\label{eq:sos-d}
\begin{aligned}
f_d^{\mathrm{sos}}
\;=\;
&\inf_{t,\ \sigma_0,\{\sigma_j\},\{p_k\}}\ t\\
\text{s.t.}\quad & t - f(x)\in Q_d(\mathcal X),
\end{aligned}
\end{equation}
and its dual is the order-$d$ moment relaxation
\begin{equation}\label{eq:mom-d}
\begin{aligned}
f_d^{\rm mom} \; =\; &\textstyle\sup_{y}\;  L_y(f)\\
  \text{s.t.}\quad
    & y_0=1,\ M_d(y)\succeq0, \ M_{d-d_{\mathcal{X}}}\bigl(g_j\star y\bigr)\succeq0,\ \forall j, \\
    & L_y(h_k\,q)=0,\ \forall k,\,\forall q\in\mathbb{R}[x],\  \deg(h_k q)\le 2d.
\end{aligned}
\end{equation}
It is immediate that $f_d^{\mathrm{mom}}\le f_d^{\mathrm{sos}}$ for all $d$, and both sequences
$\{f_d^{\mathrm{sos}}\}$ and $\{f_d^{\mathrm{mom}}\}$ are nonincreasing in~$d$.
Under mild assumptions on the description of $\mathcal X$ (e.g., the Achimedean condition), the hierarchy converges asymptotically, e.g., see \cite{lasserre2001global}.
Beyond approximating the optimal value, moment relaxations can also enable recovery of maximizers.
It is well known that if, at some order $d$, the flatness condition
\begin{equation}
\label{eq:flatness_condition}
    \rank M_s(y_d)=\rank M_{s-d_{\mathcal X}}(y_d)
\end{equation}
holds for some $s\le d$, then the relaxation is exact and an optimizer can be extracted from $M_s(y_d)$;
see \cite{henrion2005detecting}  for details.

\subsection{Lagrange multiplier expressions} \label{appsec:lagrange}

The KKT system in Equation (\ref{eq:kkt-nash}) is polynomial in $(x,\lambda,\mu)$ whenever $u_i,g_{ij},h_{ik}$ are polynomials.
In many standard constraint families, one can eliminate $\lambda$ and $\mu$ by expressing the multipliers as explicit polynomials of the primal variables, which reduces the number of variables in the SOS relaxation.

For simplicity, consider a player-wise feasible set given only by inequalities
$\mathcal X_i=\{x_i:\ g_{ij}(x_i)\ge 0,\ j\in\llbracket m_{i,g}\rrbracket\}$.
Define the matrix polynomial
\[
G_i(x_i):=
\begin{bmatrix}
\nabla g_{i1}(x_i) & \nabla g_{i2}(x_i) & \cdots & \nabla g_{i,m_{i,g}}(x_i)\\
g_{i1}(x_i) & 0 & \cdots & 0\\
0 & g_{i2}(x_i) & \cdots & 0\\
\vdots & \vdots & \ddots & \vdots\\
0 & 0 & \cdots & g_{i,m_{i,g}}(x_i)
\end{bmatrix},  
\]
and $\widehat{u}_i(x):=[ -\nabla_{x_i}u_i(x), 0,\dots,0]^\top \in \mathbb R^{1+m_{i,g}}$. 
Then stationarity and complementarity can be compactly written as
$G_i(x_i)\,\lambda_i = \widehat{u}_i(x)$, where $\lambda_i=(\lambda_{i1},\dots,\lambda_{i,m_{i,g}})^\top$.
Following \cite{nie2024nash}, if there exists a matrix polynomial $H_i(x_i)$ such that
\begin{equation}\label{eq:HiGi}
H_i(x_i)\,G_i(x_i) \;=\; I_{m_{i,g}},
\end{equation}
then every KKT multiplier vector satisfies
\begin{equation}\label{eq:lambda-poly}
\lambda_i(x)\;=\; H_i(x_i)\,\widehat{u}_i(x),
\end{equation}
so all multipliers are polynomials in $x$ and can be substituted out of the KKT system.
A sufficient condition for the existence of such an $H_i$ is that the constraint tuple $g_i$ is \emph{nonsingular} (i.e., $G_i(x_i)$ has full column rank over the region of interest), a generic condition satisfied by many standard constraint families~\citep{nie2009algebraic}. 

Depending on the class of semialgebraic set considered, it is often possible to select an explicit $H_i(\cdot)$ that satisfies Equation~(\ref{eq:HiGi}), yielding closed-form multiplier expressions.  
Writing $u_{x_j}:=\partial u/\partial x_j$, we obtain:
\begin{itemize}
\item \textbf{Box} $[0,1]^n$ with $g_j(x)=x_j$ and $g_{n+j}(x)=1-x_j$:
\[
\lambda_j(x)=-(1-x_j)\,u_{x_j}(x), \quad 
\lambda_{n+j}(x)=x_j\,u_{x_j}(x),\quad j=1,\dots,n.
\]

\item \textbf{Hypercube} $[-1,1]^n$ with $g_j(x)=1-x_j^2$:
\[
\lambda_j(x)= \tfrac{1}{2}x_j\,u_{x_j}(x),\quad j=1,\dots,n.
\]

\item \textbf{Ball/sphere constraint} $\{x:\|x\|\le 1\}$ with $g(x)=1-x^\top x$
(or $\{x:\|x\|=1\}$ with the corresponding equality form):
\[
\lambda(x)= \tfrac{1}{2}x^\top\nabla_x u(x).
\]

\item \textbf{Simplex-type inequality set} $\{x\in\mathbb R^n:\sum_{j=1}^n x_j \le 1,\ x\ge 0\}$ with
$g_0(x)=1-\sum_{j=1}^n x_j$ and $g_j(x)=x_j$:
\[
\lambda_0(x)=-x^\top\nabla_x u(x), \quad
\lambda_j(x)=-u_{x_j}(x)+x^\top\nabla_x u(x),\ j=1,\dots,n.
\]
\end{itemize}
For more details on Lagrange multiplier expressions, see~\cite{nie2019tight}.
In our SOS formulations, we use Equation~(\ref{eq:lambda-poly}) (or the closed forms when applicable) to reduce the number of decision variables, while preserving a purely polynomial description of the KKT feasibility system. This also additionally allows for improved empirical performance in our experiments (Section~\ref{sec:experiments}).

%% file: sections/badkkt.tex
The work of~\cite{kulkarni2019efficiency} established best and worst-case efficiency bounds on local NE in resource allocation games with convex utilities. In particular, they show that there exist classes of games where local NE have arbitrarily low efficiency. In this section, we utilize the notion of worst-case efficiency studied in~\cite{kulkarni2019efficiency}, which we call the \emph{price of local NE} (PoL), and show a fundamental separation between PoA and PoL. Recall that we define welfare as $W(x):=\sum_{i=1}^N u_i(x)$, and assume that it is nonnegative on the feasible set, i.e., $W(x)\ge0,\ \forall x\in\mathcal X$. The social optimum is $\mathrm{OPT}:=\max_{x\in\mathcal X} W(x)$, with $\mathrm{OPT}>0$. 



\begin{definition}[Price of anarchy and price of local NE]
Let $\mathcal X_{\mathrm{NE}}$ denote the set of Nash equilibria and let $\mathcal X_{\mathrm{local}}$ denote the set of local Nash equilibria. 
The \emph{price of anarchy} and \emph{price of local NE} are respectively:
\begin{equation}
    \mathrm{PoA}\;\coloneqq\;\inf_{x^*\in\mathcal X_{\mathrm{NE}}}\frac{W(x^*)}{\mathrm{OPT}},\qquad \mathrm{PoL}\;\coloneqq\;\inf_{x^*\in\mathcal X_{\mathrm{local}}}\frac{W(x^*)}{\mathrm{OPT}}.
\end{equation}

\end{definition}


A PoL value close to $1$ indicates that all local NE are welfare-efficient, while a small value indicates the presence of local NE with poor welfare.
Moreover, under standard regularity conditions (i.e., that NE satisfy each player’s local NE conditions), we have
$\mathcal X_{\mathrm{NE}}\subseteq \mathcal X_{\mathrm{local}}$ and hence $\mathrm{PoL}\le \mathrm{PoA}$.
The following result shows that there exist games where all NE are near-optimal ($\mathrm{PoA}\approx 1$) but local NE can be arbitrarily inefficient ($\mathrm{PoL}\to 0$). 

\begin{proposition}\label{prop:pokkt_separation}
     For every $n\ge 2$ and $\epsilon\in(0,1)$, there exists an $n$-player 
     degree-4 polynomial 
     game on $[-1,2]^n$ with strictly positive utilities that has a unique Nash equilibrium attaining $\mathtt{OPT}$ (i.e., $\mathrm{PoA}=1$). Moreover, it has a local NE $x^* \in \mathcal{X}_{\mathrm{local}}$ that satisfies $\PoL\leq \frac{\epsilon}{16-3\epsilon}$.
\end{proposition}

\begin{proof}
    Consider an $n$-player polynomial game (as defined in Section~\ref{sec:convergence_theorem}) with strategy sets $\mathcal{X}_i = [-1,2]$ and let
    \[
    u_i(x) = f_\epsilon(x_i), \qquad f_\epsilon(t) = t^4-\epsilon t^2+\epsilon.
    \]
    
    The utilities are clearly strictly positive, since $f_\epsilon(t) = (t^2 - \epsilon/2)^2 + \epsilon - \epsilon^2/4 >0$. For each $t\in[-1,2)$, it holds that
    \[
    f_\epsilon(2) - f_\epsilon(t) = (4-t^2)(4+t^2-\epsilon)>0.
    \]
    
    As such, each player's unique best response to any opponent strategy is to play $2$, independent of the other players. Hence, $\tilde{x} = (2,\dots,2)$ is the unique Nash equilibrium and welfare maximizer. Substituting $x_i=2$ for each player gives $\mathtt{OPT} = n(16-3\epsilon)$ and $\PoA=1$. 

    Next, to avoid overloading notation, we will denote a local NE by $x^\dagger\in\mathcal{X}_{\mathrm{local}}$. In particular, consider $x^\dagger = (0,\dots,0)$. $x^\dagger$ is interior, and satisfies $\nabla_i u_i(x^\dagger) = f_\epsilon'(0) = 0$ for each $i$, and hence belongs to $\mathcal{X}_{\mathrm{local}}$. For each  unilateral deviation $t$ where $0<|t|<\sqrt{\epsilon}$, it holds that
    \[
    u_i(t,x_{-i}^\dagger) - u_i(x^\dagger) = t^2(t^2-\epsilon) < 0.
    \]
    
    Hence, each player is at a strict local maximum of their own payoff, implying that $x^\dagger$ is a strict local NE. Finally, since $W(x^\dagger) = n\epsilon$, the PoL is thus upper bounded by $\epsilon/(16-3\epsilon) \to 0$ as $\epsilon \downarrow 0$. This proves the claim.
\end{proof}

%% file: appendix/cecce.tex
Consider an $N$-player finite normal-form game with pure-action sets $A_i=\{1,\ldots,m_i\}$.
Write $A:=\prod_{i=1}^N A_i$ for the set of pure-action profiles and $A_{-i}:=\prod_{j\neq i}A_j$ for the opponents' pure-action profiles.
Let $p=(p_a)_{a\in A}$ be a joint distribution over pure-action profiles, belonging to the simplex
\[
\Delta(A):=\left\{p\in\mathbb R_{\geq0}^{|A|}:\sum_{a\in A}p_a=1\right\}.
\]
Unlike in a mixed-strategy Nash equilibrium, $p$ 
are not necessarily independent distributions.

\paragraph{Correlated equilibria.}
A distribution $p\in\Delta(A)$ is a correlated equilibrium (CE) if no player benefits from changing their recommended action after observing it.
The CE set is
\[
\mathcal X_{\mathrm{CE}}=\left\{p\in\Delta(A):\sum_{a_{-i}\in A_{-i}}p_{(a_i,a_{-i})}\bigl[u_i(a_i,a_{-i})-u_i(b_i,a_{-i})\bigr]\geq0
\quad
\forall i,\ \forall a_i,b_i\in A_i\right\}.
\]

\paragraph{Coarse correlated equilibria.}
A distribution $p\in\Delta(A)$ is a coarse correlated equilibrium (CCE) if no player benefits from committing to a fixed alternative action before observing their recommendation.
The CCE set is
\[
\mathcal X_{\mathrm{CCE}}=
\left\{
p\in\Delta(A):\sum_{a\in A}p_a\bigl[u_i(a)-u_i(b_i,a_{-i})\bigr]
\geq0 \quad \forall i,\ \forall b_i\in A_i
\right\}.
\]

\paragraph{Welfare selection.}
The expected social welfare under $p$ is
\[
\overline W(p):=\sum_{a\in A}p_a W(a),
\qquad W(a):=\sum_{i=1}^N u_i(a).
\]
For $\mathcal E\in\{\mathrm{CE},\mathrm{CCE}\}$, the max-welfare equilibrium selection problem is therefore
\begin{equation}
\label{eq:ce-cce-selection}
\max_p\ \overline W(p)
\qquad
\text{s.t.}\quad p\in\mathcal X_{\mathcal E}.
\end{equation}
Both equilibrium sets are nonempty compact polytopes and hence BCSA. The simplex constraints additionally ensure that the Archimedean condition holds.

\begin{proposition}
\label{prop:ce-cce}
In every finite normal-form game, maximum-welfare CE and CCE selection admit linear programming formulations. Moreover, the corresponding Moment-SOS hierarchies are exact at relaxation order $1$.
\end{proposition}

\begin{proof}
Consider $\mathcal E\in\{\mathrm{CE},\mathrm{CCE}\}$. Let all inequality constraints defining $\mathcal X_{\mathcal E}$, including $p_a\geq0$, be collected as $g_j(p)\geq0$, and let $h(p):=\sum_{a\in A}p_a-1=0$. All these polynomials and the objective $\overline W(p)$ are affine.

Since the feasible set is nonempty and compact, linear programming strong duality yields constants $\alpha_j\geq0$ and $\beta\in\mathbb R$ such that
\[
W_{\mathcal E}^*-\overline W(p)=\sum_j\alpha_j g_j(p)+\beta h(p),
\]
where $W_{\mathcal E}^*$ is the optimal welfare. Each $\alpha_j$ is a constant SOS polynomial, and every term has degree at most $1$. Thus,
\[
W_{\mathcal E}^*-\overline W \in Q_1(\mathcal X_{\mathcal E}),
\]
which proves exactness of the Moment-SOS hierarchy at relaxation order $1$.
\end{proof}

%% file: appendix/proofs.tex

\subsection{Proof of Theorem~\ref{thm:sos_equilibrium_selection}}
\label{appsubsec:sos_equilibrium_selection}
\begin{proof}
\emph{(NE case).}
Let $f_d^{\mathrm{NE}}$ be the optimal value of the order-$d$ moment/SOS relaxation for Equation~(\ref{eq:welfare_max_ne}).
By construction, $f_d^{\mathrm{NE}}$ is a monotonically nondecreasing sequence of lower bounds on $W^*_{\mathrm{NE}}$.
Since $W^*_{\mathrm{NE}}-W(x)\ge 0$ for all $x\in \mathcal X_{\mathrm{NE}}$, for any $\varepsilon>0$ the polynomial
$W^*_{\mathrm{NE}}-W(x)+\varepsilon$ is strictly positive on $\mathcal X_{\mathrm{NE}}$.
By Putinar's Positivstellensatz~\citep{putinar1993positive}, there exist SOS polynomials $\{\sigma_j\}$ and polynomials $\{p_k\}$ such that
$W^*_{\mathrm{NE}}-W(x)+\varepsilon = \sigma_0(x) + \sum_j \sigma_j(x)g_j(x) + \sum_k p_k(x)h_k(x)
\in Q(\mathcal{X}_{\mathrm{NE}})$.
For $d$ large enough to accommodate the degrees in the certificate above, this implies
$W^*_{\mathrm{NE}}\le f_d^{\mathrm{NE}}+\varepsilon$.
Since $\varepsilon$ is arbitrary, $f_d^{\mathrm{NE}}\uparrow W^*_{\mathrm{NE}}$ as $d\to\infty$ \citep{lasserre2001global,laurent2008sums}.

If, at some order $s\le d$, the optimal moment sequence satisfies a flatness/rank condition, i.e., $\mathrm{rank}\,M_s=\mathrm{rank}\,M_{s-d_{\mathcal X_\mathrm{NE}}}$,
then by the flat extension theorem the truncated sequence admits a finitely supported representing measure.
Its atoms lie in $\mathcal X_{\mathrm{NE}}$ and achieve objective value $f_d^{\mathrm{NE}}=W^*_{\mathrm{NE}}$ \citep{lasserre2008semidefinite,laurent2008sums},
so one can extract a maximum-welfare Nash equilibrium.


\emph{(Local NE case).}
The same argument applies to Equation~(\ref{eq:welfare_max_kkt}) with $\mathcal{X}=\mathcal X_{\mathrm{KKT}}$:
denoting the order-$d$ relaxation value by $f_d^{\mathrm{KKT}}$, the Archimedean condition yields
$f_d^{\mathrm{KKT}}\uparrow W^*_{\mathrm{KKT}}$ and flatness implies extraction of an atomic optimal measure, hence a maximum-welfare local Nash equilibrium.

For finite convergence, we invoke standard genericity-based zero-dimensionality arguments for polynomial KKT systems.
Under genericity assumptions on the polynomial data (utilities and constraint polynomials), the KKT equations define a zero-dimensional complex variety \citep[Theorem~A.1]{nie2024nash}.
In particular, the set of real KKT candidates is finite.
For polynomial optimization over an Archimedean semialgebraic set with a finite set of global optimizers,
existing results imply that the Lasserre hierarchy is exact at some finite order and satisfies a flatness condition, so the global optimum and optimizers are recovered in finitely many steps (e.g., see \cite{laurent2008sums,lasserre2008semidefinite}).
Therefore, under these standard genericity conditions, the SOS hierarchy for Equation~(\ref{eq:welfare_max_kkt}) exhibits finite convergence.
\end{proof}

\subsection{Proof of Proposition~\ref{prop:sos-concave-exactness}}
\label{appsubsec:sos-concave-exactness}
\begin{proof}
Let $x^*\in\mathcal X$ be a global maximizer.
By SOS-concavity, the problem is a convex optimization
problem in maximization form. Slater's condition
guarantees the existence of multipliers
$\lambda_j\geq0$ and $\mu_k\in\mathbb R$ satisfying
\begin{equation}
\label{eq:sos-concave-kkt}
\begin{aligned}
\nabla W(x^*)
&+\sum_j\lambda_j\nabla g_j(x^*)
+\sum_k\mu_k\nabla h_k(x^*)=0,\\
\lambda_jg_j(x^*)&=0,\qquad \forall j.
\end{aligned}
\end{equation}

Define
\[
F(x):=-W(x)-\sum_j\lambda_jg_j(x)
-\sum_k\mu_kh_k(x).
\]
Since the equality constraints are affine,
\[
\nabla^2 F(x)
=-\nabla^2W(x)
-\sum_j\lambda_j\nabla^2g_j(x).
\]
As $W$ and $g_j$ are SOS-concave and
$\lambda_j\geq0$, the polynomial $F$ is SOS-convex.

Moreover, Equation~(\ref{eq:sos-concave-kkt}) implies
$\nabla F(x^*)=0$. By \cite[Lemma~2.5]{lasserre2009convexity},
$F(x)-F(x^*)$ is SOS. Hence there exists
$\sigma\in\Sigma[x]$ such that
$F(x)-F(x^*)=\sigma(x)$.
Complementary slackness and primal feasibility give
$F(x^*)=-W^*$. Rearranging yields
\[
W^*-W(x)
=\sigma(x)+\sum_j\lambda_jg_j(x)
+\sum_k\mu_kh_k(x).
\]
The degree of $\sigma$ does not exceed the maximum
degree of the polynomials defining the problem.
Thus the representation belongs to
$Q_{d_0}(\mathcal X)$.

Since $W^*-W\in Q_{d_0}(\mathcal X)$,
$t=W^*$ is feasible for the order-$d_0$
SOS relaxation, implying
$W_{d_0}^{\mathrm{SOS}}\leq W^*$.
Conversely, every feasible SOS bound is an
upper bound on $W^*$, so
$W_{d_0}^{\mathrm{SOS}}\geq W^*$.
Hence $W_{d_0}^{\mathrm{SOS}}=W^*$,
establishing first-level exactness.
\end{proof}

\subsection{Proof of Proposition~\ref{prop:aggregative-exactness}}
\label{appsubsec:aggregative-exactness}
\begin{proof}
Let
\[
p^*:=\max_{s\in[-A,A]}p(s),
\qquad q(s):=p^*-p(s).
\]
By construction, $q(s)\geq0$ for all
$s\in[-A,A]$.
We use the Markov--Luk\'acs representation
for univariate polynomials that are nonnegative on
an interval \citep{lukacs1918verscharfung,polya1972problems,nie2025polynomial}.

\emph{Case 1: $m=2r$.}
There exist univariate polynomials
$v_0,v_1$ with
$\deg v_0\leq r$ and
$\deg v_1\leq r-1$ such that
\begin{equation}
\label{eq:aggregative-even}
q(s)=v_0(s)^2+(A^2-s^2)v_1(s)^2.
\end{equation}

Observe the polynomial identity
\begin{equation}
\label{eq:aggregate-box-identity}
A^2-S(x)^2
=A\sum_i a_i(1-x_i^2)+\sum_{i<j}a_ia_j(x_i-x_j)^2.
\end{equation}
Substituting $s=S(x)$ into
Equation~(\ref{eq:aggregative-even}) and using
Equation~(\ref{eq:aggregate-box-identity}) gives
\[
q(S(x))
=v_0(S(x))^2
+\sum_{i<j}a_ia_j
  \bigl[(x_i-x_j)v_1(S(x))\bigr]^2
+\sum_i Aa_i v_1(S(x))^2(1-x_i^2).
\]
Since $a_i>0$, this is an SOS representation
using the original box constraints
$1-x_i^2\geq0$. Every term has degree
at most $2r$, so
$q(S(x))\in Q_r(\mathcal X)$.

\emph{Case 2: $m=2r+1$.}
The Markov--Luk\'acs representation gives
polynomials $v_0,v_1$, each of degree at
most $r$, such that
\[
q(s)=(A+s)v_0(s)^2+(A-s)v_1(s)^2.
\]
Using the identities
\[
A\pm S(x)
=\frac12\sum_i a_i
\left[(1\pm x_i)^2+(1-x_i^2)\right],
\]
we obtain
\begin{align*}
q(S(x))
={}&\frac12\sum_i a_i
 \bigl[(1+x_i)v_0(S(x))\bigr]^2\\
&+\frac12\sum_i a_i
 \bigl[(1-x_i)v_1(S(x))\bigr]^2\\
&+\frac12\sum_i a_i
 \bigl[v_0(S(x))^2+v_1(S(x))^2\bigr]
 (1-x_i^2).
\end{align*}
Again, all multipliers are SOS, and
the representation has degree at most
$2r+2$. Hence
$q(S(x))\in Q_{r+1}(\mathcal X)$.


Combining the two cases and recalling that
$W^*-W=Nq(S(x))$, we obtain
$W^*-W\in Q_{d_0}(\mathcal X)$.
Thus, $W^*$ is feasible for the order-$d_0$
SOS problem.
Since every feasible SOS bound is an upper bound on $W^*$, the relaxation value equals $W^*$.
Therefore, the Moment-SOS hierarchy is exact at its first admissible order $d_0$.
\end{proof}

%% file: appendix/add_expts.tex
\subsection{Implementation Details} 
We implement all of our experiments in Julia using standard scientific computing packages, together with an off-the-shelf \texttt{SumOfSquares} package~\citep{legat2017sos,weisser2019polynomial}. All experiments are run on a desktop PC with an AMD Ryzen Threadripper 3960X (24-core) CPU, 128\,GB RAM, and an NVIDIA GeForce RTX 3070 (8\,GB) GPU, running a 64-bit version of Windows 10 Pro (22H2).

\subsection{Experiment 1: Global Optimality of SOS}
\label{subsec:equilibrium-selection-experiments}
\subsubsection{NE selection in finite normal-form games}
\label{subsec:exp_finite}

As an illustrative experiment, we study a two-player congestion game with resources $E=\{e_1,e_2,e_3\}$.
Player~1 chooses $A=\{e_1\}$ or $B=\{e_2\}$, while Player~2 chooses $C=\{e_2\}$ or $D=\{e_3\}$.
Using $e_1$ or $e_3$ costs $c_1$ or $c_3$, respectively.
Each user of the shared resource $e_2$ pays $c_{2,\mathrm{solo}}$ when using it alone and $c_{2,\mathrm{both}}$ when both players use it. All four cost parameters are nonnegative.
Utilities are negative costs, so welfare is $W(s)=-(\operatorname{cost}_1(s)+\operatorname{cost}_2(s))$ (higher is better).
To test equilibrium selection, we randomly sample $(c_1,c_3,c_{2,\mathrm{solo}},c_{2,\mathrm{both}})$ and retain instances in which both $(A,C)$ and $(B,D)$ are Nash equilibria.
Their welfare values are $-(c_1+c_{2,\mathrm{solo}})$ and $-(c_3+c_{2,\mathrm{solo}})$, respectively, and therefore differ whenever $c_1\neq c_3$.
As a welfare-based selector, we solve Equation~(\ref{eq:welfare_max_ne}) over the finitely many Nash inequalities
(two pure deviations per player) and simplex constraints. By Theorem~\ref{thm:sos_equilibrium_selection}, SOS returns a Nash equilibrium that maximizes welfare.


We compare two decentralized online-learning baselines: (i) linear multiplicative weights update (MWU)~\citep{palaiopanos2017multiplicative} and (ii) regret matching$^+$ (RM$^+$)~\citep{anagnostides2025convergence}, studied for Nash equilibrium computation in congestion games and approximate Nash equilibrium computation in potential games, respectively.
For both methods, we run $T=3000$ iterations, which empirically suffice to achieve a Nash deviation gap of at most $10^{-6}$ in all tested runs.
MWU uses a constant step size $\epsilon=0.005$, which keeps all multiplicative factors positive for the sampled cost range, satisfying the step-size condition in~\cite{palaiopanos2017multiplicative}.
For each instance and each method, we perform $100$ random interior initializations $(x_0,y_0)\sim\mathrm{Unif}(0,1)^2$ and record which Nash equilibrium the final iterate converges to.
We sample $(c_1,c_3,c_{2,\mathrm{solo}},c_{2,\mathrm{both}})$ independently from uniform ranges
$c_1,c_3\sim\mathrm{Unif}[0,20]$, $c_{2,\mathrm{solo}}\sim\mathrm{Unif}[0,5]$, and $c_{2,\mathrm{both}}\sim\mathrm{Unif}[10,50]$,
and then run the algorithms on the subset of games whose only pure Nash equilibria are $(A,C)$ and $(B,D)$. We evaluate $50$ games, and Table~\ref{tab:mwu_sos_random_cg} reports $10$ of these games for illustration.

\subsubsection{Local NE selection in non-concave games}
\label{subsec:exp_kkt}

A large proportion of the non-concave games literature studies two-player zero-sum min-max problems of the form
$\min_x\max_y\ F(x,y)$, where $F(x,y)$ is non-convex non-concave. This is also a natural setting to compare with decentralized min-max methods (see e.g.,~\cite{daskalakis2023stay}).
However, in strict zero-sum games with $(u_1,u_2)=(-F,F)$, the social welfare is always constant, and it is not meaningful to perform welfare-based equilibrium selection.
To enable welfare-based selection without changing the set of equilibria, we apply an \emph{equilibrium-preserving modification}
of utilities:
\begin{equation}
\label{eq:shaping}
    \tilde u_1(x,y)=-F(x,y)+g(y),\qquad
    \tilde u_2(x,y)= F(x,y)+h(x),
\end{equation}
where $g$ and $h$ are polynomials that depend only on $y$ and $x$ respectively.
These additions leave each player's best responses and KKT conditions unchanged, while inducing
nonconstant welfare $\widetilde W(x,y)=\tilde u_1(x,y)+\tilde u_2(x,y)=g(y)+h(x)$. Formally, we have the following result.

\begin{proposition}
\label{prop:shaping_invariance}
Let $\mathcal G$ be the zero-sum game with utilities $(u_1,u_2)=(-F,F)$ on $\mathcal X\times\mathcal Y$, and let $\tilde{\mathcal G}$ be the modified game defined in Equation~(\ref{eq:shaping}) on the same strategy sets. Then $\mathcal G$ and $\tilde{\mathcal G}$ have identical Nash and local Nash equilibrium sets.
\end{proposition}

\begin{proof}
For fixed $y$, the added term $g(y)$ is independent of Player~1's action $x$, so
\[
\arg\max_{x\in\mathcal X}\{-F(x,y)+g(y)\}
=
\arg\max_{x\in\mathcal X}\{-F(x,y)\}.
\]
Similarly, for fixed $x$, adding $h(x)$ leaves Player~2's best-response set unchanged. Thus, the Nash equilibrium sets coincide.

Moreover, $\nabla_x\tilde u_1=-\nabla_xF=\nabla_xu_1$ and $\nabla_y\tilde u_2=\nabla_yF=\nabla_yu_2$. Since the strategy sets are unchanged, both games have the same first-order equilibrium conditions and hence the same local Nash equilibria.
\end{proof}





We now provide an illustrative example of a non-concave min-max instance from~\cite{daskalakis2023stay}. Consider the min-max problem
$F(x,y)=x^3+2xy-y^2$, $(x,y)\in[-1,1]^2$.
Solving the local NE system for this problem yields exactly three local NE: $(0,0)$, $(-1,-1)$, and $(-\tfrac23,-\tfrac23)$.
For the equilibrium-preserving modification in Equation~(\ref{eq:shaping}), we sample quadratic polynomial functions
$g(y)=a_1y^2+b_1y+c_1$ and $h(x)=a_2x^2+b_2x+c_2$ with coefficients i.i.d.\ from $\mathrm{Unif}[-R,R]$, letting $R=3$.
The set of local NE is unchanged, while $\tilde W=g+h$ varies across the three equilibria.

For each run of the experiment, we run the SOS hierarchy to solve Equation~(\ref{eq:welfare_max_kkt}) on the modified game, i.e., maximize $\tilde W$ over the KKT-feasible local NE set $\mathcal X_{\mathrm{KKT}}$.
We use the multiplier-elimination identities from Section~\ref{appsec:lagrange}: in this example the multipliers reduce to
$\lambda_1=\frac{1}{2}x(-3x^2-2y)$ for player~1 and $\lambda_2=\frac{1}{2}y(2x-2y)$ for player~2.
As a baseline, we report the decentralized method of~\cite{daskalakis2023stay} run on the original objective $F$ 
(equivalently, on the modified game, since the modification is equilibrium-preserving). As discussed in the main text, STON'R always selects the same local NE regardless of welfare, while our method always returns the max-welfare local NE.


Overall, this illustrates that convergence to a local NE does not by itself guarantee high welfare, while SOS enables explicit welfare-based equilibrium selection.

\subsection{Experiment 2: Structured Polynomial Games}
\label{subsec:first-level-exactness-experiments}


\subsubsection{First-level exactness in socially SOS-concave games}
\label{subsec:sos-concavity-experiment}

We construct a family of polynomial games where individual
utilities are fixed to be non-concave throughout, and a parameter can change the social welfare from SOS-concave to non-concave. These two settings are constructed to have the same equilibrium set and polynomial degree.


Consider a game with $3r$ players, partitioned into $r$ groups of three. We index each player by $(b,i)$, where $b\in\{1,\ldots,r\}$ denotes the group and $i\in\{1,2,3\}$ denotes the player within that group. Player $(b,i)$ chooses $(x_{b,i},y_{b,i})\in[-1,1]^2$, and players interact only within their own group. 
Let $x=(x_{b,i})_{b,i}$ and $y=(y_{b,i})_{b,i}$ denote the joint strategy vectors. For each $i$, define $j=1+(i\bmod 3)$ and $k=1+((i+1)\bmod 3)$. For a parameter $\theta\geq 0$ controlling social welfare, player $(b,i)$ receives utility
\[
u_{b,i}^{\theta}(x,y)
=\frac{10}{3}
-\frac12\bigl(x_{b,j}^2+x_{b,k}^2\bigr)
+\theta(x_{b,j}-x_{b,k})^2
-y_{b,i}^2+\frac14y_{b,i}^4-\frac14y_{b,j}^4.
\]
Summing the utilities cancels the quartic terms and gives
\[
W_{\theta,r}(x,y)
=10r-\sum_{b=1}^r\sum_{i=1}^3
       \bigl(x_{b,i}^2+y_{b,i}^2\bigr)+\theta\sum_{b=1}^r\sum_{1\leq i<j\leq3}
       (x_{b,i}-x_{b,j})^2.
\]
Every individual utility is non-concave on the strategy box, since
${\partial^2u_{b,i}^{\theta}}/{\partial y_{b,i}^2}
=-2+3y_{b,i}^2>0$
for $|y_{b,i}|>\sqrt{2/3}$.
Thus, the individual utilities are not SOS-concave.
Nevertheless, the equilibrium set is simple to characterize. Player $(b,i)$'s utility does not depend on their own $x_{b,i}$, so every $x_{b,i}\in[-1,1]$ is a best response. Its dependence on their own $y_{b,i}$ is $-y_{b,i}^2+y_{b,i}^4/4$, whose unique maximizer and stationary point on $[-1,1]$ is $y=0$.
Consequently, for every $\theta\geq0$,
$\mathcal X_{\mathrm{NE}}=\mathcal X_{\mathrm{KKT}}
=[-1,1]^{3r}\times\{0\}^{3r}$.
This equilibrium set admits a description using SOS-concave box inequalities and affine equalities, satisfying Slater's condition at $(x,y)=(0,0)$.
Thus, maximum-welfare Nash and local Nash equilibrium
selection both reduce to maximizing $\widetilde W_{\theta,r}(x):=W_{\theta,r}(x,0)$ over $[-1,1]^{3r}$.
Writing $x_b=(x_{b,1},x_{b,2},x_{b,3})$, we obtain $\widetilde W_{\theta,r}(x)=\sum_{b=1}^r F_\theta(x_b)$,
where
\[F_\theta(x_b)
=10-\sum_i x_{b,i}^2+\theta\sum_{i<j}(x_{b,i}-x_{b,j})^2
=10-(1-3\theta)\sum_i x_{b,i}^2
-\theta(\sum_i x_{b,i})^2.\]
Thus, the welfare is SOS-concave for $0\leq\theta\leq1/3$.
We compare $\theta=1/4$ with the non-concave case $\theta=1$.
We report results for $r=8$, corresponding to $24$ players,
$48$ original strategy variables, and $24$ variables after
eliminating $y=0$. Moreover, since we have analytically derived the optimal local NE, we denote the optimal social welfare by $W^*$ and assess the numerical exactness of the SOS method with a relative tolerance of $10^{-6}$. The results of this experiment are given in Table~\ref{tab:sos-concavity-runtime}.

\subsubsection{First-level exactness in common-interest aggregative games}
\label{subsec:aggregative-exactness-experiment}

We next examine common-interest aggregative games with non-concave
welfare. We vary both the number of players and the utility degree
to verify exactness at the first admissible relaxation order and
evaluate its computational cost.

Consider an $N$-player game in which player $i$ chooses $x_i\in[-1,1]$.
All players receive the same utility
\[
u_i(x)=q_{N,m}(x):=2+T_m(S_N(x)), \qquad
S_N(x):=\frac1N\sum_{i=1}^N x_i,
\]
where $T_m$ is the degree-$m$ Chebyshev polynomial
of the first kind, defined recursively by
$T_0(s)=1$, $T_1(s)=s$,
$T_{j+1}(s)=2sT_j(s)-T_{j-1}(s)$.
For example, $T_2(s)=2s^2-1$ and $T_4(s)=8s^4-8s^2+1$.
For every $m\geq2$, $T_m''(1)=m^2(m^2-1)/3>0$, so $T_m$ is not concave on $[-1,1]$. Consequently, both the shared utility $q_{N,m}$ and social welfare $W_{N,m}=Nq_{N,m}$ are non-concave.


Since $S_N(x)\in[-1,1]$, $|T_m(s)|\leq1$ on the interval
and $T_m(1)=1$. Hence, the optimal utility (shared across all players) is precisely
$q_{N,m}^*=3$, attained at $x=\mathbf1$.
Every global maximizer of the utility is a Nash equilibrium
and hence a local Nash equilibrium, yielding
$W^* = \max_{x\in\mathcal X_{\mathrm{NE}}}W_{N,m}(x)
=\max_{x\in\mathcal X_{\mathrm{KKT}}}W_{N,m}(x)
=N\max_{x\in[-1,1]^N}q_{N,m}(x)=3N$.
Thus, maximum-welfare equilibrium selection can be done via the
equivalent maximization problem over the players' \emph{shared utilities}.


We run the experiment for 
$N\in\{2,4,6,8\}$ and $m\in\{2,4,6,8\}$,
giving $16$ configurations.
As in the previous experiment, we evaluate numerical exactness against $W^*$ with
a tolerance of $10^{-6}$. The results are given in Table~\ref{tab:aggregative-first-level-runtime}.